\documentclass[twocolumn]{aastex63}
\usepackage{gensymb}

\usepackage{graphicx}	
\usepackage{amsmath}	
\usepackage{amssymb}	
\usepackage{bm}
\usepackage{epstopdf}
\usepackage{verbatim}
\usepackage{natbib}
\usepackage{hyperref}
\usepackage{float}
\usepackage{color}
\usepackage{footnote}
\usepackage[normalem]{ulem}

\begin{document}
\title{Fourier Frequency-Dependent Inter-Band X-ray Time Lags in the Blazar Mrk 421 Using AstroSat}

\author[0000-0003-1101-8436]{Agniva Roychowdhury}
\affiliation{National Centre for Radio Astrophysics - Tata Institute of Fundamental Research, Ganeshkhind, Pune 411007, India.}
\email{agniva.physics@gmail.com}

\author{Susmita Das}
\affiliation{Saha Institute of Nuclear Physics, 1/AF, Bidhannagar, Kolkata 700064, India.}
\affiliation{School of Astrophysics,  Presidency University, 86/1 College Street, Kolkata 700073, India.}

\author{Ritaban Chatterjee}
\affiliation{School of Astrophysics,  Presidency University, 86/1 College Street, Kolkata 700073, India.}

\author{Gulab C. Dewangan}
\affiliation{Inter University Center for Astronomy and Astrophysics, Pune - 411 007, India.}

\begin{abstract}
We present the results of our analysis of 500 ks X-ray light curves of Mrk 421 from the Soft X-ray Imaging Telescope and the Large Area X-Ray Proportional Counter instrument onboard the Indian space telescope \textit{AstroSat} during January 2017 and April 2019. Our observation covered a broad range of energies from 0.7 to 20 keV, where, among three different energy bands, we find evidence of zero lag in 2017 and hard lags of $\sim$ few hours in 2019. Since during these epochs X-ray emission from Mrk 421 has predominantly been synchrotron, we propose that our result is a manifestation of the energy dependence of the acceleration and synchrotron cooling timescales, where the dominant emission timescale determines the sign of the lag. We further carry out a Fourier-resolved lag analysis and find that the inter-band time delays between Fourier frequencies are consistent with zero for the 2017 epoch and log-linearly decrease to zero as a function of Fourier frequency in 2019. A change in sign of lag with Fourier frequency is usually observed in Seyfert galaxies as an X-ray reverberation lag, and recent developments in theoretical modelling of jet emission from blazars report similar occurrences. We predict that such a phenomenon, although not a statistically significant finding in this work, can naturally arise due to velocity stratification in the blazar jet.
\end{abstract}




\section{Introduction}

Astrophysical jets are collimated linear features of magnetized plasma ejected from near accreting compact objects \citep{blandford19}. They are found ubiquitously throughout the Universe spanning pc to Mpc scales, as revealed by high-resolution radio and other multi-wavelength observations \citep[e.g.,][]{asad09}. A subclass of active galactic nuclei (AGN), called blazars, have a prominent relativistic jet pointed within $\sim$ 10$^{\circ}$ of our line of sight \citep[e.g.,][]{blan78,urry95}, the emission from which is Doppler boosted by a factor of 10-10$^4$ \citep[e.g.,][]{ghis93} in the observer's frame, resulting in a jet-dominated emission spectrum, spread across a broad range of wavelengths, sometimes from low energy radio to very high energy (VHE) $\gamma$-radiation. The broadband spectral energy distribution (SED) of blazars exhibits a double-hump feature \citep[e.g.,][]{vonm95,fos98}, among which the lower-energy hump is attributed to synchrotron emission \citep[e.g.,][]{urry82} by highly relativistic electrons in the jet in the presence of a magnetic field. Based on the leptonic model of jets, the higher-energy hump is due to inverse-Compton scattering of synchrotron-seed photons termed synchrotron self-Compton \citep[SSC; e.g.,][]{bott07} or photons from an external source such as the broad line region or the dusty torus termed external Compton (EC) process \citep[EC; e.g.,][]{sik94,sik09} by the same high-energy electrons. Based on the location of the synchrotron and Compton humps, blazars are broadly divided into three categories: high synchrotron peaked (HSP), intermediate synchrotron peaked (ISP), and low synchrotron peaked (LSP), in which the synchrotron peak is in the X-ray-UV, UV-optical, and IR- submillimeter wavelength ranges, respectively \citep[e.g.,][]{pad95}. As a further categorization, if the emission lines are weak, or the equivalent width of emission lines is $\lesssim5$\AA, the corresponding blazars are named BL Lac objects, while those with stronger emission lines, suggestive of stronger accretion power, are named flat spectrum radio quasars (FSRQs) (e.g., \citealt{stickel91, stocke91, urry95})

Due to relativistic beaming, blazar emission is dominated by that from the jet. Hence, its X-ray variability is driven by physical processes in the jet, such as acceleration of particles presumably due to propagation of shock waves in the jet, energy loss due to radiation, turbulence in the magnetic field and density \citep[e.g.,][]{marsch02,hughes05}. Due to Doppler boosting, the timescale of variability is shorter in the observer's frame by the Doppler factor ($\delta\lesssim\mathcal{O}(10)$). Blazars exhibit strong characteristic variation in emitted flux at timescales of $\sim$yr to $\sim$min at some or all parts of the electromagnetic spectrum \citep{ulrich97}. The timescale of variability (generally dominated by the cooling timescale) is shorter for emission generated by higher-energy electrons in synchrotron emission. In blazars, the X-ray production may be dominated by synchrotron, SSC, or EC processes, or a combination based on the nature of its SED. In HSP blazars, the synchrotron peak is at UV-soft X-rays, which implies that the observed soft X-rays are produced by the highest-energy part of the electron distribution by the synchrotron process. Hence, the X-ray variability timescale is shorter than that at lower frequencies, and it is expected to be produced by electrons very close to their acceleration site before they find enough time to radiatively lose energy. 

Markarian 421, located at a redshift of 0.03, was detected as the first extragalactic source of TeV photons \citep{punch92}. Its synchrotron peak is usually at the soft X-ray energies, and it is one of the brighter blazars in the X-ray frequencies. Mrk 421 is highly variable at all wavelengths and has been the subject of many multi-wavelength studies over the last few decades (e.g., \citealt{george88,ahnen16,abey17,abey20,acciari21,arbet21} and references therein).  

Fast (sub-day) X-ray variability studies of blazars are, in general, plentiful and more so for Mrk 421 (e.g., \citealt{tak96,fos00,mas04,sato08,garson10,paliya15,ata21,das23}) with numerous analyses of soft and hard X-ray variability, primarily through power spectral density and cross-correlation studies. It is now clear that the source is extremely dynamic, with lag direction and magnitude varying across epochs, including epochs where no significant lags were observed. For example, \citet{das23} studied the hard and soft X-ray variability of Mrk 421 (along with another blazar) using multiple epochs of AstroSat observations and found strong correlation in each case, with a range of time lags spanning hard lag, soft lag, as well as no significant lag. In this study, we carry out a more detailed time-domain analysis of the two most well-sampled and few-days-long AstroSat light curves of Mrk 421 among the above epochs in order to extract additional information about the physical properties and their evolution in this blazar. For that purpose, we divide the light curves into narrower energy bands so that the energy dependence of the variability properties may be resolved better. In addition to the analysis in the time domain, we also study the hard-soft X-ray correlation properties in the Fourier space so that the relation among the components of the variability having similar time-scales may be probed.

A phase spectrum computes the cross-correlation in the Fourier domain, providing the phase difference/time lag between the components having the same Fourier frequency in the two light curves. In the case of unbeamed AGN, the phase spectrum has revealed, for example, two different kinds of lags. The hard X-ray band lags the soft when the variability timescales are longer, while the opposite occurs for shorter-timescale variability. The low Fourier frequency hard lag is a manifestation of the so-called ``propagating disk fluctuations'' \citep{lyub97,mch08,uttley14}, while the high-frequency soft lag (called ``reverberation lag") is driven by reflection of coronal emission by the accretion disk (e.g., \citealt{kara16}). 

However, the phase spectrum of blazar variability at any wave band has been calculated in only one previous case, namely, for Mrk 421 using BeppoSAX X-ray data \citep{zhang02}. Light curves of sufficiently long duration at multiple bands with appropriately fine time resolution have not been available using which a phase spectrum with sufficient frequency resolution and signal-to-noise ratio may be computed. The phase spectrum calculated by \citet{zhang02} shows approximately constant positive time delay at the lower Fourier frequencies and an abrupt change to negative time delay at a higher value of frequency. 

In this work, we present a comprehensive temporal analysis of highly time-resolved Mrk 421 X-ray light curves of length $\sim$500 ks through 0.7-20 keV band observed during two epochs (January 2017 and April 2019) using India's AstroSat-SXT (0.3-8 keV) and AstroSat-LAXPC (3-80 keV). In section 2, we talk about the properties of the data used and the methods of data extraction. In section 3, we conduct a multi-band soft-hard X-ray cross-correlation, including finding frequency-dependent time lags. In section 4, we discuss the possible implications of our results in the context of blazar physics.

\section{Data}
\begin{figure*}
    \centering
    \includegraphics[width=\linewidth]{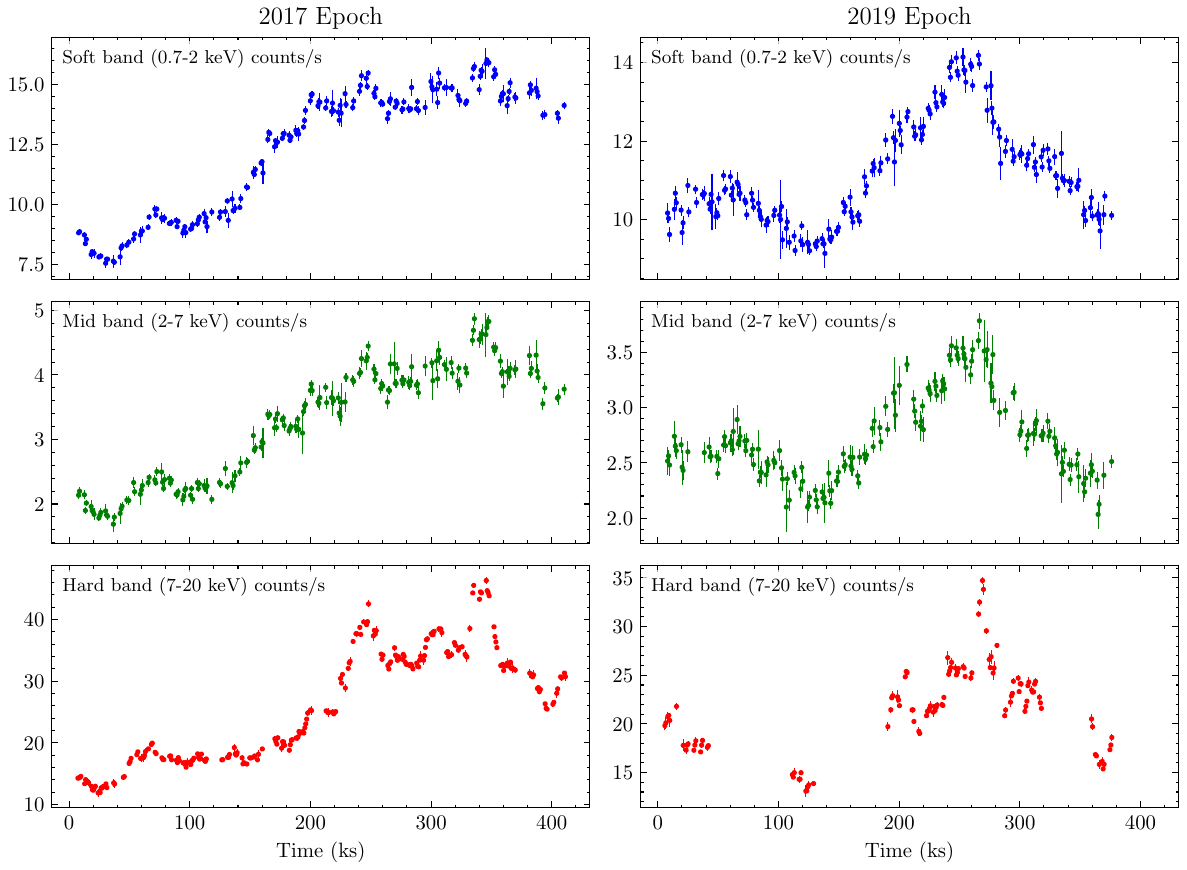}
    \caption{The left panels display the softest, mid-energy, and hardest light curves during the 2017 epoch in the top, middle, and bottom row, respectively. The right panels display the same during the 2019 epoch.}
    \label{fig:all_lc}
\end{figure*}
\textit{AstroSat} is India's first dedicated space telescope \citep{rao16}. It was launched in 2015 September. It can observe the sky simultaneously with all five of the instruments onboard at UV, and soft and hard X-rays (up to 150 keV). We observed Mrk 421 with the Soft X-ray Telescope (SXT) and the Large Area X-ray Proportional Counter (LAXPC) instruments onboard \textit{AstroSat} during 2017 January 3 to 8 for a total of 400 ks. SXT and LAXPC observe at 0.3$-$8 keV and 3$-$80 keV energies, and their observing efficiencies are $\sim$25\% and $\sim$40\%, respectively. Hence, the total exposure time is 98 ks for SXT and 180 ks for LAXPC. 

\subsection{SXT}
SXT is a focusing telescope sensitive to 0.3$-$8.0 keV energies \citep{singh16,sin17}. The Level-1 SXT data are first analyzed using the {\tt sxtpipeline} tool provided as a part of the recent SXT data analysis package ({\tt AS1SXTLevel2-1.4b}). This pipeline generates the Level-2 cleaned event files for all orbits individually, which are then merged using the auxiliary tool {\tt sxtpyjuliamerger} provided by the instrument team\footnote{\url{http://astrosat-ssc.iucaa.in/?q=data\_and\_analysis}}. The merger script takes care of the duplicate events and time overlap, if any. The resulting event file is then used to generate the source spectrum, light curves, and the image using the standard \textit{heasoft} tools. A circular area with a radius of 15$'$ centered at the source position is used to make the source region \citep{chat18}. As the source count rate is not very high (i.e., $< 40$ cts/s), the effects of pile-up were not considered here. Background counts for respective energies, derived by the instrument team using deep background observations across the sky, are used to correct the observed light curves. This is performed to avoid introducing extra noise in the source light curve because of the extremely low statistics in the background light curves made from the thin 15$'-$18$'$ annulus available around the source region. While it is possible that a small amount of artificial variation may be introduced if a simultaneous background is not used, we note that no high solar activity was reported close to our observing period, and the variability at the soft and hard bands of the SXT and LAXPC are strongly correlated, which indicates that the observed variability is not significantly affected by the background variations, if at all. 

\subsection{LAXPC}
The LAXPC is sensitive in the 3$-$80 keV energy range. It consists of a set of three identical units of proportional counters, making the effective detector area $\sim$6000 cm$^2$ and nearly co-aligned with the satellite axis \citep{Antia2017}. We use the \texttt{LAXPCsoftware:~format(A)} package, available at the \textit{AstroSat} Science Support Cell (ASSC) website\footnote{\url{http://astrosat-ssc.iucaa.in/?q=laxpcData}}, to analyze the LAXPC Level-1 data. 
The list of Level-1 data tree in the appropriate format, including all data and attitude files, as suggested in the help document, is used as input along with other information such as energy range and binsize entered interactively from the command line. The South Atlantic Anomaly, Bright-Earth, and the other attitude-related corrections are made using the default parameters given by the instrument team. This package generates the Level-2 standard products, namely, spectra and light curves for the source. For the background, we use the \textit{``Faint source background estimation"} scheme \citep{misra21}. To optimize between the inclusion of photons of energy up to 50 keV and minimizing the cosmic ray background, we include in our analyses count rates from the top layer.

\subsection{Light Curves}

We generate contemporaneous photon count light curves at $0.7-2$ keV and $2-7$ keV energy ranges from SXT, and $7-20$ keV range from LAXPC for the two epochs: 2017 January 3--8, and 2019 April 23--28. 
We are using the intrinsic count rate variability in our analysis instead of the physical energy flux, which is model-dependent. Our focus is on the $\sim$minutes-hour scale variability in the relatively narrow energy ranges ($0.7-2$, $2-7$, $7-20$ keV) and within the $\sim$5 day interval of the individual light curves. To compute the light curves in energy units, we need to carry out spectral modeling for each bin. \citet{das25} generated light curves of Mrk 421 in energy units during those epochs, but the shortest time bin that could be used while keeping the best-fit spectral parameters sufficiently constrained was 10 ks, given the sensitivity of SXT and LAXPC. \citet{das25} found that the energy light curves follow patterns similar to the count rate light curves. With all of the above in mind, we believe using the count rate light curves is suitable for the purpose of this work and will provide robust results.

We avoid SXT data below 0.7 keV due to uncertainties in its response and effective area at that range \citep[e.g.,][]{singh16,zahir2021}. We do not use LAXPC data above 20 keV because the LAXPC background noise becomes significant above that energy \citep{das23}. We restrict the lower end of the energy range of the LAXPC light curves to 7 keV to avoid any significant overlap with that of the SXT light curves.

In this work, we are studying the variability at 1800 s timescale, and comparing the nature of this high-time-resolution variability between multiple energy bands within the X-ray range. If we attempt to do the same with light curves in energy units, we need to carry out time-resolved spectroscopy. To obtain sufficient signal-to-noise ratio in each bin for that computation, the bin width needs to be much longer than 1800 s, given the sensitivity of AstroSat's SXT and LAXPC. In Das \& Chatterjee (2025, MNRAS 539, 3582),  We used an energy range of $0.7-20$ keV in that case, which is obviously much broader than we use here. In this work, we are studying inter-band time lags, the values  of which are often shorter than 10 ks, and how that varies with the Fourier frequency. Therefore, the main analysis presented in this work cannot be meaningfully carried out with light curves in energy units. We note that , the spectral variability, within the few days span of the light curves used here, is not expected to be very significant, and the count light curve is supposed to be a satisfactory representation of the blazar's intrinsic fluctuations. 

Figure \ref{fig:all_lc} displays the light curves used for this work, binned to 1800 seconds to enable consistent time-domain analysis, as discussed in the following sections.

\section{Analyses and Results}

This section provides a brief discussion on the light curves used in this work against a historical backdrop of Mrk 421 X-ray variability, and a detailed analysis of time lags in each of the three pairs of the light curves, for both 2017 and 2019 epochs.

\subsection{X-Ray Variability in Mrk 421 and this work}

Mrk 421 is one of the brighter extragalactic X-ray sources in the sky and has been observed numerous times by most X-ray telescopes. Its X-ray variability over time-scales of years has been studied by several authors \citep[e.g., in recent years,][]{kap2018b, kap2018a, kap2020, kap2024, goy20, tay26}. They show that the mean flux ($\mu$) and its standard deviation ($\sigma$) during 2005-25 are $\sim 10^{-9}$ and $\sim 6 \times 10^{-10}$ erg\,cm$^{-2}$\,s$^{-1}$. The flux goes above $\mu + 3\sigma$ at six epochs during the above interval. For the two epochs studied in this work, the average flux is $\sim$10-20\% above the mean flux during 2017-23 \citep{das25}. So, these are typical flux states close to the mean.

The source shows multiple flaring episodes, with a few large ones exceeding a $\gtrsim 10$ times increase in flux within a short interval in 2008 August, 2013 April, 2018 January and 2019 June (see \citealt{gokus24} for an XMM-Newton detection of the 2019 June flare). Our epoch in the first week of 2017 January shows a moderate flare with fluxes $\gtrsim5-6$ times higher than November-December 2016. For the last week of 2019 April, our second epoch, the variability does not show any significant evidence of flaring, and is consistent with the flux state in March and May 2019. While the computed mean and variance of the 2017 and 2019 light curves are similar, historical literature as above suggests Mrk 421 was in a flaring state in 2017 January and not in April 2019. Further, photon indices, using \texttt{SWIFT-XRT}, were found to be in the range of $\sim(2.00-2.10)\pm(0.40-0.70)$ for \textit{both} the epochs, where large error bars have made direct epoch to epoch comparison in our case difficult.

\begin{figure*}
\centering
  \includegraphics[width=\textwidth]{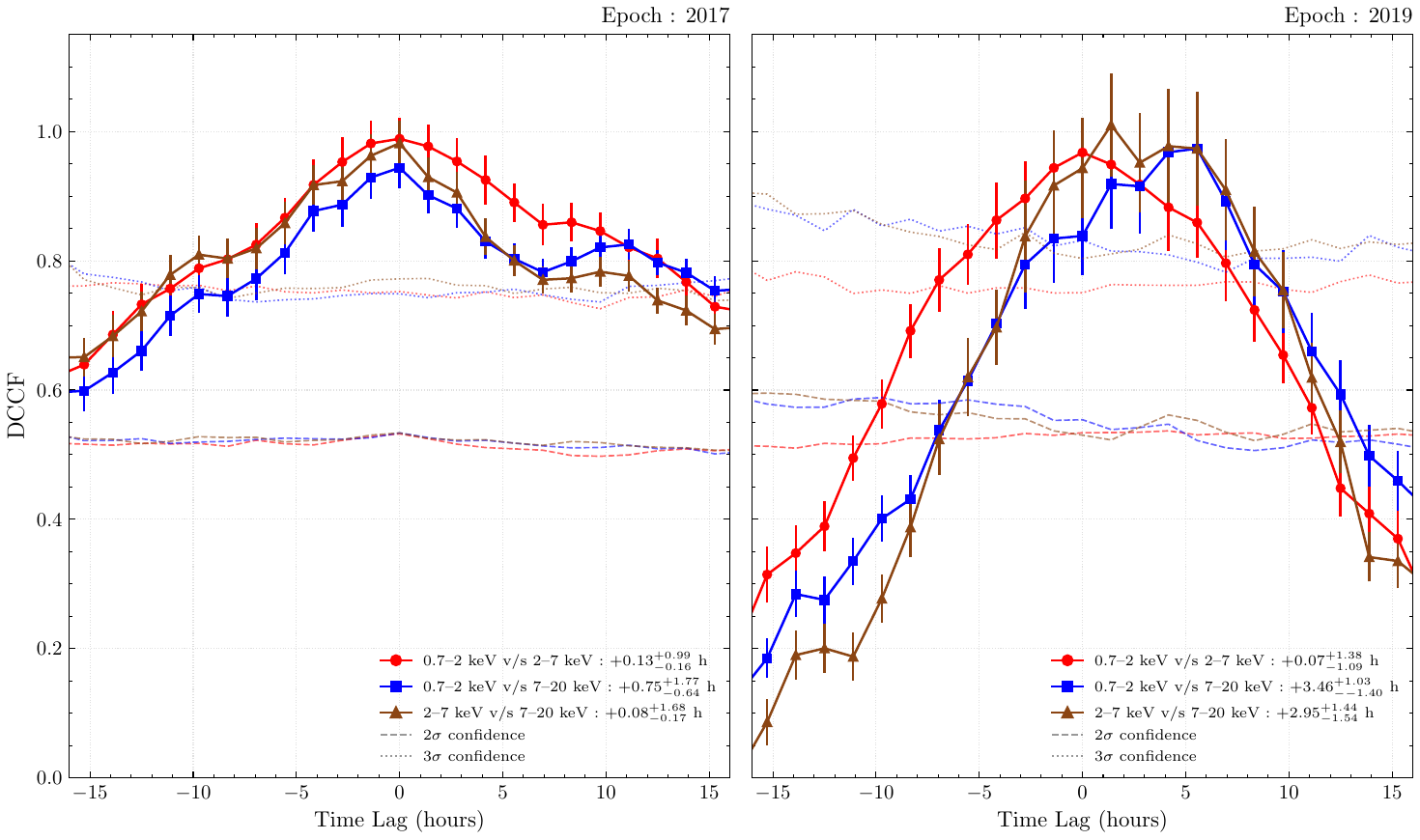}
  \caption{Left: DCCF plots for the 2017 epoch for all the pairs. Right: DCCF plots for the 2019 epoch for all the pairs. Time-lag values, in each case, are denoted within the plots. Confidence estimates have been plotted in both panels, with $2\sigma$ and $3\sigma$ DCCFs shown by dashed and dotted lines, respectively, for each of the pairs.}
  \label{fig:dccf}
\end{figure*}

\subsection{Cross-Correlation}

We computed the discrete cross-correlation function (DCCF; \citealt{edel88}) of each pair among the SXT 0.7-2 keV (soft) and 2-7 keV (mid), and LAXPC 7-20 keV (hard) light curves. The light curves were binned at $1800$-s intervals, and hence, to be consistent, we set the minimum detectable lag value to $0.5$ hour, implying that if one starts from the same origin, a delay can only be produced by shifting one light curve in units of $0.5$ hour with respect to the other. Figure \ref{fig:dccf} shows the multi-band DCCF plots for both epochs 2017 and 2019. Table \ref{dccf_table} lists the centroid time lags (computed using a symmetric window of 80\% of the peak DCCF value) among three bands for both epochs, where the uncertainties have been calculated using the model-independent method of flux randomization and random subset selection \citep[FR-RSS;][]{pet98}. Each of our light curves have $\sim 200$ points, reducing statistical fluctuations to $\sim 7\%$ for FR-RSS. 

To ascertain the significance of the determined lags, we simulated 10000 random light curves \citep{tim95}, with no input lag, in each energy band based on the power spectral density \citep{chat18} to compute the corresponding $2\sigma$ and $3\sigma$ levels of the resulting DCCF distribution \citep{acc20, acciari21}. They have been plotted for both the epochs with the corresponding colors for the bands in dashed and dotted lines, respectively in Figure \ref{fig:dccf}. For the 2017 epoch, the correlations for all the cases show a lag that is consistent with zero. The DCCFs are not strictly symmetric, as also visible in the error bars for the lags, but the overall behaviour is consistent with zero lag nevertheless. In contrast, in 2019, only the softest pair has a lag consistent with zero, while we see hard lags for the other pairs. The results have been separately discussed in the following section.

\begin{table*}
\begin{center}
\caption{Time lags from DCCF between each pair from 0.7-2 keV, 2-7 keV and 7-20 keV light curves for the two epochs. Positive sign indicates a hard lag. Corresponding DCCF values have been provided alongside the time lags.}
\begin{tabular}{ccc}\\
\hline\hline
Energy Band &  DCCF, Time lag (hr) & DCCF, Time lag (hr) \\
& January 2017 & April 2019 \\
\hline
\\
0.7-2 v/s 2-7 keV & 0.98, $0.13^{+0.99}_{-0.15}$ & 0.97, $0.07^{+1.38}_{-1.09}$\\
0.7-2 v/s 7-20 keV  & 0.89, $0.75^{+1.77}_{-0.64}$ & 0.93, $3.46^{+1.03}_{-1.40}$ \\
2-7 v/s 7-20 keV & 0.93, $0.08^{+1.68}_{-0.17}$ & 0.89, $2.95^{+1.44}_{-1.54}$\\
\\
\hline 
\label{dccf_table}
\end{tabular}
\end{center}
\end{table*}

\subsection{Phase spectra}
\label{sec:pspec}

The phase spectrum measures the time delay between a pair of light curves as a function of their Fourier frequency or timescale. The ``phase shifts'' are measured from the argument of the average cross spectrum in every frequency bin, and the corresponding time delay is obtained by the ratio of the phase shift to $2\pi$ times the average frequency of the bin. The phase shift $\phi(f)$ and the corresponding Fourier time lag $\tau(f)$ are written as follows: 
$$
\phi(f)={\rm Arg}[\langle{S^*(f)H(f)}\rangle] 
$$
$$
\tau(f)=\phi(f)/(2\pi f),
$$
where $S(f)$ and $H(f)$ are the Fourier transforms of the two discrete uniformly sampled light curves and the mean is computed over all the segments. We used the methods outlined in  \citep{vaughan97, nowak99} to calculate the same. The coherence function, defined as the degree of linear correlation between two light curves, was also computed using \cite{nowak99}, for purposes of ascertaining the phase-lag significance.

\begin{figure*}
\centering
\hbox{
      \includegraphics[width=0.5\textwidth]{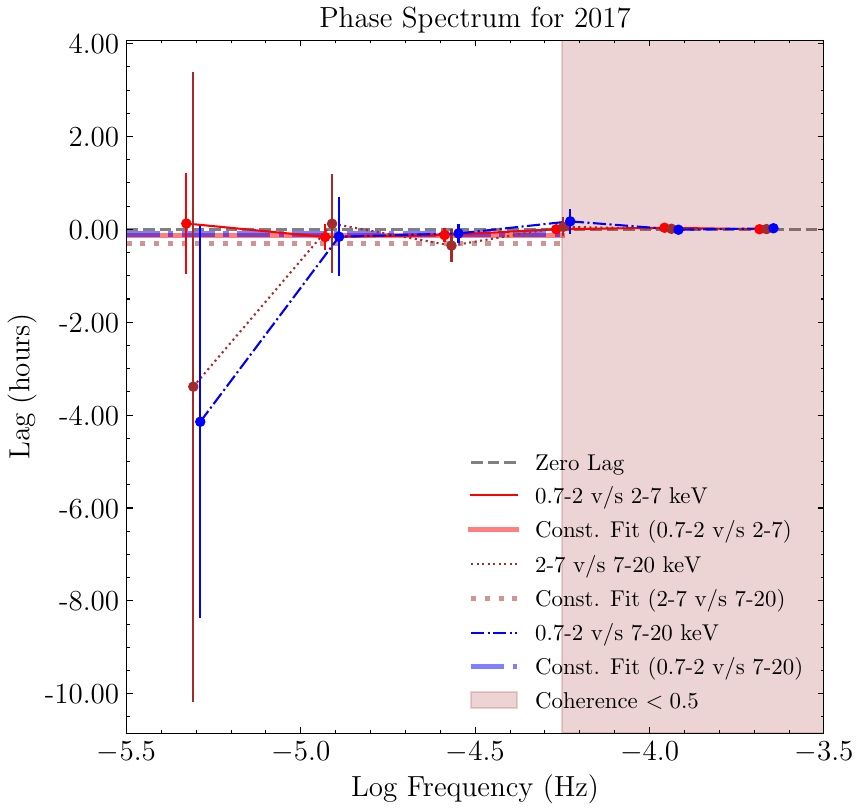}
    \includegraphics[width=0.475\textwidth]{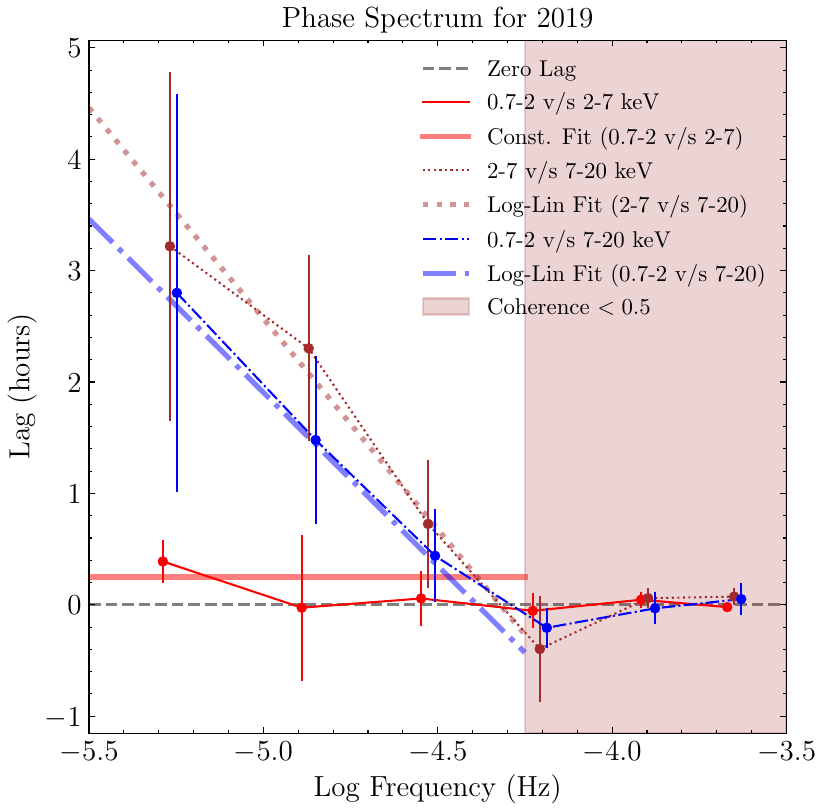}
    }
  \caption{Left: The phase spectra for the three pairs of light curves during the 2017 epoch. The lags are consistent with zero/constant lag through all frequencies for all pairs. Right: The phase spectra for the three pairs of light curves for the 2019 epoch. The general trend involves a hard lag at low frequencies to zero at higher frequencies, evident in well-defined log-linear fits to the soft-mid and mid-hard pairs. The soft-hard pair shows a zero lag. Note that all the pairs have been shifted very slightly in frequency to make the error bars discernible. The pink shaded area represents the part of the frequency space, in which the coherence is low.}
  \label{fig:phspec}
\end{figure*}

\begin{figure*}
    \centering
    \vbox{
    \includegraphics[width=\linewidth]{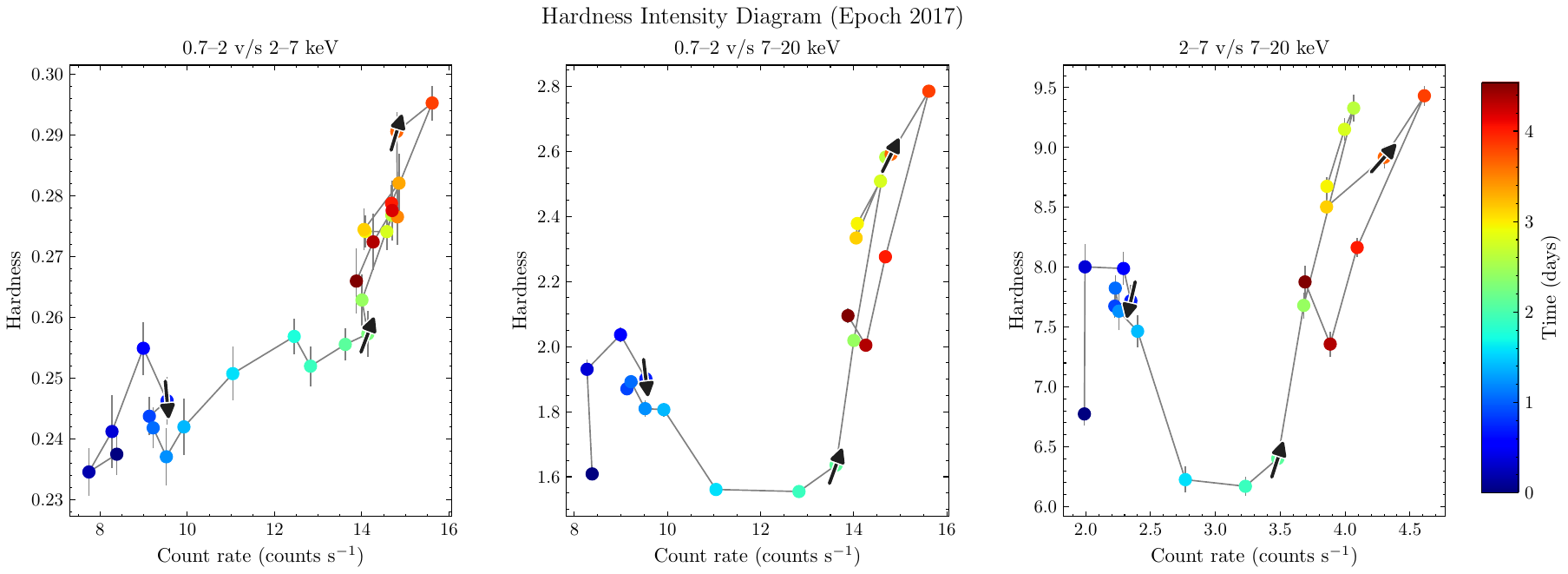}
    \includegraphics[width=\linewidth]{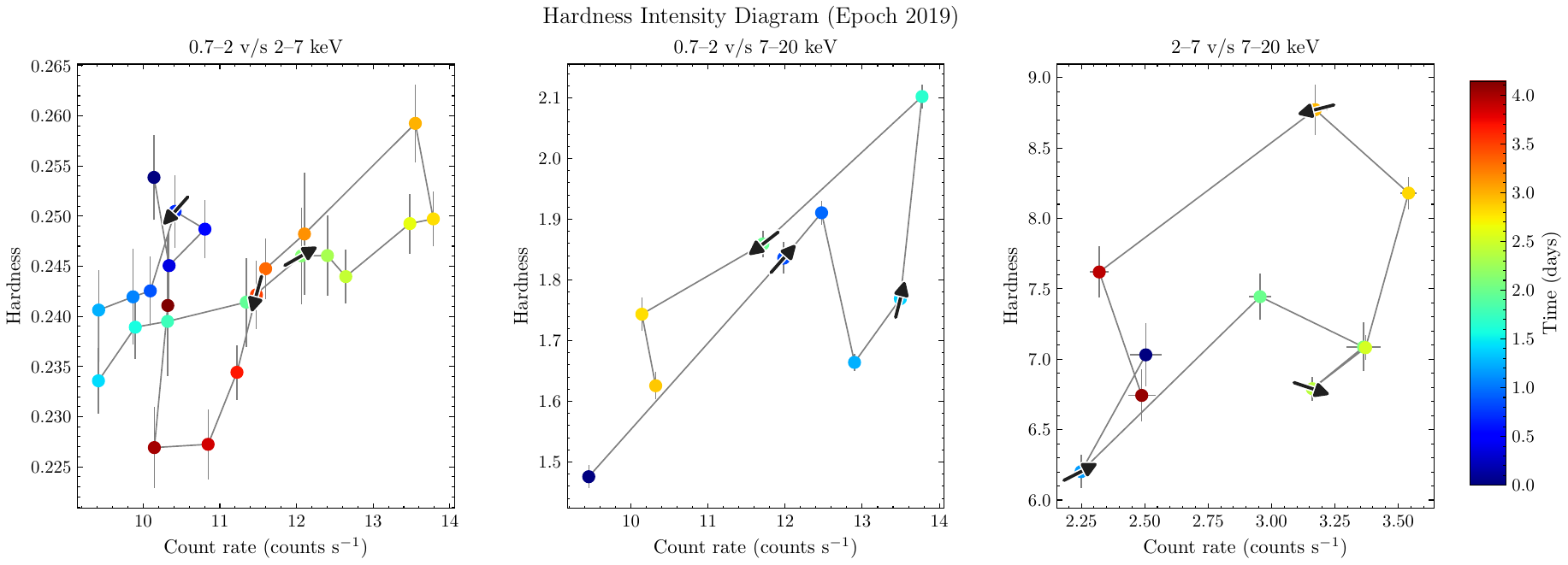}
    }
    \caption{Hardness (H) v/s Intensity (I, count rate) plots for all light curve pairs for each epoch, colored by timestamp and directional arrows provided to track time evolution of the (H, I) pairs. Upper panel : corresponding figure for the 2017 epoch, which shows no hysteresis, only an overall increase with time. Lower panel: the 2019 epoch shows a clear anti-clockwise movement of the (H, I) points for each of the epochs, consistent with hard lags.}
    \label{fig:hardness}
\end{figure*}

The phase lags remain bounded to [-$\pi$,$\pi$], and when a lag exceeds either of the boundaries, it sharply changes sign. Hence, a lead of $\pi$+$\alpha$ may, in reality, imply a lag of $\alpha$ \citep{nowak99}. Since the time lag is then obtained by dividing the phase lag by $2\pi \, f$, it implies that if the time lag exceeds the timescale of fluctuations at a certain frequency (or $\tau(f)\gtrsim(2f)^{-1}$), there is a sudden change in the sign of the lag. Therefore, a change in the sign of the lag may be physically meaningful or may be artificially caused due to the above mathematical convention. This implies that in order to constrain the change in sign accurately, the light curves need to be well-sampled and the Fourier-frequency binning must be carefully applied when computing the phase spectrum. On the other hand, the method of determining the cross-spectrum requires the light curves to be evenly sampled. Hence, the light curves we have used here have been binned to an interval of $\sim1800$ second with empty bins filled using simple linear interpolation of neighboring bins. Without interpolation, the correlation time lag magnitudes varied by 10-20\%, but the overall behavior remains unchanged. Since the exact lag magnitudes have not been used to compute blazar parameters, interpolation was deemed suitable.

We have used the publicly available code \texttt{stingray} \citep{huppen19} to compute the phase spectrum. Figure \ref{fig:phspec} displays the phase spectra for three pairs of X-ray light curves each, for the 2017 and 2019 epochs. All frequencies higher than the minimum frequency at which the coherence drops below $0.5$ for any pair of light curves have been shaded accordingly. Mean lag values in that region are most uncertain and hence have been ignored. At both epochs, the lag is consistent with zero at the high-frequency end of the spectra due to division by $f$, as mentioned above. 

In 2017, the lags are consistent with zero through the entire frequency range and a constant lag ($\sim0$) fit cannot be ruled out at a statistically significant level. The lag at the lowest frequency included in the spectra shows a hint of soft lag, but the errors are large enough to make all the lags consistent with zero even at lower frequencies. In 2019, the phase spectra for the soft-mid and mid-hard pairs start with a hard lag, as suggested by the DCCF plots as well, then essentially become consistent with zero at higher frequencies. These two pairs are found to be consistent with a log-linear fit, showing a difference from a constant lag at a $\sim2\sigma$ level. The soft-hard pair (in red), in contrast, is consistent with zero or almost constant lag. A possible change in lag sign for the soft-mid and mid-hard bands is evident beyond $\sim\log(f)=-4.5$, but it is in the low coherence region and/or consistent with zero. The plots for both epochs are consistent with the DCCF pictures, with no statistically significant change in sign through frequency.

\subsection{Hardness v/s Intensity Diagrams}

Clockwise or counter-clockwise hysteresis pattern in the X-ray hardness-intensity diagram of blazars, including Mrk 421, have been used as indicators of soft and hard lag, respectively, by several authors \citep[e.g.,][]{acc20,das23,abe2024,abe2025}. In this subsection, we compute the hardness ratio for each light curve pair, per epoch, and plot it against the observed count rate (intensity) of the softer light curve. Figure \ref{fig:hardness} shows the (Hardness, Intensity) plots with 2017 and 2019 data in the upper and lower panels, respectively. In both panels, $0.7–2$ \textit{versus} $2–7$ keV, $0.7–2$ \textit{versus} $7–20$ keV, $2–7$ \textit{versus} $7–20$ keV results are shown in the left, middle and right panels, respectively. Each data point has been color-coded by the corresponding timestamp to track time evolution and multiple arrows are displayed to denote the direction of change. One can discern a clear difference between the two epochs. In 2017, a net increase in the hardness with counts is noted with no hysteresis pattern. In contrast, for 2019, an anti-clockwise movement is noted, which is a direct signature of hard lags, similar to what is observed in the DCCF and phase spectral plots. In this study, we are probing very small values of time delays ($\sim$ a few hours), which may have large fractional uncertainties. Therefore, another method, such as the above study of the hysteresis pattern, can provide necessary support to the results we obtain, as we found here.

\section{Discussion}

\subsection{Cross-correlation Time Lags}
\label{sec:lag_dccf}

We find that the hard and soft X-ray variability of Mrk 421 are correlated during both the 2017 and 2019 epochs, at a $\gtrsim 3\sigma$ level. This confirms that the soft and hard X-ray emission are produced by the same electron distribution through synchrotron radiation. For the 2017 epoch, the lags between each of the light curve pairs are consistent with zero, with a minor asymmetry toward the positive lags. For 2019, the lags in all pairs except the softest pair are positive, with a strong asymmetry in the DCCF towards hard lags. The softest pair has a lag consistent with zero. All of this is consistent with previous work on the same source by \cite{das23}. 

The light curves used in our analysis span over 500 ks, and comprise multiple short-term flares of widths $\lesssim$ 80 ks. The time delays between the soft and hard X-ray light curves we have obtained here are an average effect of inter-flare delays, and hence they may be a mixture of various contributing timescales. The acceleration ($t_{\rm acc}$) and cooling timescales ($t_{\rm cool}$) for X-ray synchrotron are generally of the order of day to sub-day, which may be probed using the light curves used here. As most of the X-rays are produced due to synchrotron emission, a time delay in short-term variations of flux can be likened to the energy dependence of $t_{\rm acc}$ and $t_{\rm cool}$ \citep{tash95,zhang02a}. 

Following \cite{zhang02a} and \cite{rav04}, the synchrotron cooling and acceleration timescales in the observer's frame can be written as
\begin{equation}
\label{eqn:cool}
t_{\rm cool}(E)=3.04\times10^{3}(1+z)^{1/2}B^{-3/2}\delta^{-1/2}E^{-1/2}\,s
\end{equation}
\begin{equation}
\label{eqn:acc}
t_{\rm acc}(E)=9.65\times10^{-2}(1+z)^{3/2}\xi B^{-3/2}\delta^{-3/2}E^{1/2}\,s,
\end{equation}
where $B$ is the magnetic field, $z$ is the redshift of the source, $\delta$ is the Doppler factor ($=[\Gamma(1-\beta\cos\theta)]^{-1}$, where $\theta$ is the angle between the jet and our line of sight, $\beta$ is the bulk jet speed and $\Gamma=(1-\beta^2)^{-0.5}$), $\xi$ is the ``acceleration efficiency" and $E$ is the observed energy of the emitted photon.

From the above, it is clear that the sign of the lag is sensitive to the dominant radiation timescale. Hard lags can occur when acceleration is slow, therefore dominating the emission of X-ray photons, where electrons need to be accelerated for a longer time to produce hard photons than softer photons. In this case, $t_{\rm acc}$ $\gtrsim$ $t_{\rm cool}$ which is supposed to occur when the bands lie close to the synchrotron peak. In contrast, if acceleration is nearly instantaneous, cooling processes dominate the system ($t_{\rm acc}\ll t_{\rm cool}$). In this case, soft photons lag hard photons. Therefore, for hard lags, we have $\Delta t(\rm hard)=t_{\rm acc}(E_{\rm hard})-t_{\rm acc}(E_{\rm soft})$ and for soft lags, $\Delta t(\rm soft)=t_{\rm cool}(E_{\rm soft})-t_{\rm cool}(E_{\rm hard})$. It is worthwhile to examine the lag magnitudes if they are consistent with the above equations. There is no change in the sign of lag either between epochs or through Fourier frequencies. The only effect is the emergence of visible positive (hard) lag in 2019. From Equation \ref{eqn:acc}, it can be seen that it will take $\eta\simeq\sqrt{M_{7-20}/M_{2-7}}$ times longer to accelerate the electrons producing 7-20 keV photons than those producing 2-7 keV radiation, where $M_{\rm band}$ simply refers to the mean energy in the band. Using $M_{2-7}\sim3.5$ keV and $M_{7-20}\sim11$ keV power-law spectrum with a negative index of $\sim 1.0$, the hard lag magnitude must be approximately higher by a factor of $\eta\gtrsim3$ for the 7-20 keV case than 2-7 keV. Figure \ref{fig:dccf} and Table \ref{dccf_table} show this is approximately consistent with the case of the 2019 epoch, where the hard lag, taking reference as of 0.7-2 keV, with respect to $7-20$ keV is $\gtrsim3$ times larger than $2-7$ keV, up to a $1\sigma$ error.

The fact that the 2017 epoch shows lag consistent with zero and in 2019 we have a hard lag implies that the acceleration and cooling timescales have evolved over the duration. This is also evident from the hardness-intensity diagrams in Figure \ref{fig:hardness} where the 2017 epoch shows no hysteresis while in 2019 we see a counterclockwise time evolution of the H-I diagram \citep[e.g.,][]{abe2024}. Since in 2019 it is most likely an acceleration-dominated regime, in 2017 it must therefore be a regime intermediate between cooling and acceleration. Similar methodology, used in \cite{das23} for a sample of blazars including Mrk 421, depicts different hysteresis directions consistent with the sign of the DCCF lag and representative of the blazar state. If we assume both epochs are tracing the exact same emission region for the source, it is possible that a slight drop in Doppler factor $\delta$ would allow the acceleration timescale to surpass the cooling timescale, as in Equation \ref{eqn:both}, because the latter has a stronger dependence on $\delta$. Further, the acceleration efficiency may be time-dependent or we may have multiple emitting regions, which change character over time.
Mrk 421 is a highly dynamic object and often the SSC component can shift toward the lower energies. In high flaring states, X-rays are predominantly synchrotron emission through $\sim$ 0.3-200 keV \citep[e.g.,][]{ban19}. However, in low states, an SSC contamination may be present in the data, and may be more dominant above 20 keV (see for example, \citealt{kat16}). In our case, on the other hand, the maximum energy is only $\simeq20$ keV. Therefore, even if the hardest photons have some SSC contribution, it is unlikely to affect our analysis. Hence, the light curves presented here are dominated by X-ray synchrotron emission, and it is the interplay between acceleration or cooling of high-energy electrons that results in different signs of the lags. The reason why there may be a dependence of the time lags on Fourier frequency is relatively unexplored, and we have discussed the same in the following sections.

\label{sec:lag_dccf}

\subsection{Fourier Frequency-Resolved Lag Spectrum}

Phase differences between light curves can be translated to time lags, as discussed in Section \ref{sec:pspec}. A phase spectrum, therefore, allows a Fourier frequency-resolved view of the time lags between the variability at different energy bands. The phase-spectral shapes obtained from the 2017 and 2019 light curves are quite different from each other, as shown in Figure \ref{fig:phspec}. In 2017, while a non-zero lag or a change in its sign does not occur, there is a possibility the lag switches sign from a positive to a negative value in 2019 as the frequencies go from lower to higher values, even though it is not statistically significant at a $>3\sigma$ level possibly due to low coherence at higher frequencies. Hard lags may be caused by slow acceleration of electrons, while soft lags may be due to radiative cooling.  

In addition, the simulated phase spectrum obtained by \cite{fink14} is broadly similar in shape to what we have obtained in Figure \ref{fig:phspec}. \cite{lewis16} used a spectral energy distribution (SED) model derived from \cite{fink14,fink15} to fit the Mrk 421 X-ray data of \cite{zhang02}. A closer look at the phase-spectrum of \cite{zhang02} shows that the time lag remained $\sim$ constant at lower frequencies until suddenly changing sign at a higher frequency. This may be an intrinsic property of the emission process or may arise due to poor time resolution or phase wrapping, which would essentially modify a gradual change of sign to a sudden one. \cite{lewis16} found from theoretical simulation of multi-wavelength variability of blazars that if the hard X-ray light curve rises earlier and decays more slowly than that at the soft X-rays, then a hard lag at lower frequencies and a soft lag at higher frequencies, as observed by \cite{zhang02}, may be reproduced. However, electrons emitting hard X-ray synchrotron radiation should decay faster than those emitting soft X-rays. Therefore, it is not clear how the variability as mentioned by \cite{lewis16} may be produced unless there is a significant contribution to the hard X-rays from lower-energy electrons via the IC process. However, in the light curves of Mrk 421 used here, the IC process does not contribute significantly, as mentioned before.

A change of sign, if observed, in the phase spectrum can be explained in the following way. From Equations \ref{eqn:cool} and \ref{eqn:acc}, it is clear that 
\begin{equation}
\label{eqn:both}
\eta=\frac{t_{\rm acc}}{t_{\rm cool}}=\frac{A\xi(1+z)E}{\delta}
\end{equation}

where we absorbed all the numerical constants into $A$. Such a lag spectrum can be explained by the behaviour of $\eta$ with Fourier frequency, which depends directly on the ratio $\xi(f)/\delta(f)$. For a hard lag to change to a soft lag, if $\xi$ is taken to be a constant and $\eta=\eta(f)$ such that $\eta(f)$ decreases with Fourier frequency $f$. Since all variability timescales in a blazar are reduced by $\delta$ in the frame of the observer, faster variations arise from regions of higher $\delta$ than slower variations, or $f\propto\delta$. This implies $\eta\propto1/f$ for constant $\xi$. Assuming the angle to the line of sight $\theta$ remains constant (for $\theta\lesssim1/\Gamma$, $\delta\simeq\Gamma$ where $\Gamma$ is the bulk Lorentz factor), a jet with a mild ($\lesssim$ factor of 1.5-2) stratification in $\Gamma$ would produce a light curve where slower variations (lower $\Gamma$ implying lower $f$) and faster variations (higher $\Gamma$ implying higher $f$) are dominated by the acceleration and cooling timescales respectively such that $\eta(f)$ decreases with $\delta$ or essentially $f$. Jets may have an internal structure consisting of a fast-moving `spine' near the axis and a slow `sheath' around it \citep[e.g.,][]{tav08, glp10, blasi13}, which is basically a transverse velocity gradient. More sensitive future observations of blazar phase-spectra are hence expected to detect a change in sign of lag through increase in Fourier frequency.

\section{Conclusions}

1. We have explored lag properties of light curves of Mrk 421 observed with SXT and LAXPC onboard Astrosat in 2017 and 2019. The discrete cross-correlation function shows statistically significant correlation among the soft (0.7-2 keV), mid (2-7 keV) and hard (7-20 keV) bands for both the epochs, with lags consistent with zero in 2017 and an evidence of hard lag in 2019, implying a shift towards an acceleration dominated regime in 2019. It is possible that changes in the Doppler factor or the presence of multiple emitting regions might have driven this shift.

2. The hardness v/s intensity diagrams for the 2017 and 2019 epochs reveal no pattern in 2017 for any of the light curve pairs, while it shows an anti-clockwise movement in 2019, consistent with the hard lag picture.

3. We computed the Fourier-frequency resolved lag-spectrum (phase spectra) for all the light curves at each epoch. The spectrum in 2017 shows lags consistent with zero through almost the entire range in Fourier frequency. In contrast, the 2019 spectrum is more complex, with hard lags at lower frequencies to lags either consistent with zero or soft lags with low significance at higher frequencies.

4. We predict that a velocity-stratified jet (in any direction; transverse or longitudinal) might give rise to changes in lag signs when the variability timescale, i.e., the Fourier frequency, changes. This can arise naturally in jets with a spine and sheath structure.

5. Hysteresis and cross-correlation analyses have been used significantly over the last few decades to investigate energy- and epoch-dependent time lags between \textit{total} light curves in blazars, as a probe of the blazar emission state. The introduction of a Fourier frequency-resolved (light curves decomposed into Fourier components) time-lag analysis in this paper, decades after an early analysis by \cite{zhang02} was possible only using fast timing data of Mrk 421, obtained from AstroSat. The phase-spectral shape shows similarities with that in Seyfert galaxies, but it is most likely because lags at higher frequencies must tend to zero by dint of the technique itself. Further, since the dynamics of X-ray emission are widely different for blazars and Seyfert galaxies, it is not possible to draw any corollary between them. With further and well-sampled blazar light curves in different wavebands, future studies of the lag-spectra, combined with conventional methods, may shed more light on blazar physics.

\section*{Acknowledgments}

This publication has made use of data from the Astrosat mission of the Indian Space Research Organisation (ISRO), archived at the Indian Space Science Data Centre (ISSDC). ARC thanks the referee for their comments that improved the paper and acknowledges the support of the Department of  Atomic Energy, Government of India, under the project 12-R\&D-TFR-5.02-0700 and the DST-INSPIRE Fellowship, and insightful discussions with Arijit Sar. RC and SD thank IUCAA for their hospitality and usage of their facilities during our stay at different times as part of the university associateship program. RC thanks ISRO for support under the \textit{AstroSat} archival data utilization program, Presidency University for support under the Faculty Research and Professional Development (FRPDF) Grant, and acknowledges financial support from ANRF through a SURE grant (File No. SUR/2022/001503) and an ARG grant (ANRF/ARG/2025/003315/PS).

\section*{Data Availability}


\bibliography{version3}
\bibliographystyle{aasjournal}



\end{document}